\documentclass[aps,pra,floatfix,twocolumn,nofootinbib]{revtex4-2}

\usepackage{bm}
\usepackage{graphicx}
\usepackage{amsmath}
\usepackage{amssymb}
\usepackage{bbm}
\usepackage{xcolor}
\usepackage{url}

\newcommand{\nn}{\nonumber \\}
\renewcommand{\d}{{\rm d}}
\newcommand{\br}{\textbf{r}}
\newcommand{\bs}{\textbf{s}}
\newcommand{\bq}{\textbf{q}}

\newcommand{\bv}{\mathbf v}
\newcommand{\bh}{\mathbf h}

\newcommand{\bS}{\mathbf S}
\newcommand{\bQ}{\mathbf Q}
\newcommand{\DAO}{D_{\rm AO}}

\begin{document}
\title{Zernike-mode correction of SPDC waves in atmospheric turbulence}

\author{Hakob Avetisyan}
\affiliation{Alikhanyan National Laboratory (Yerevan Physics Institute), 2 Alikhanyan Brothers Street, Yerevan 0036, Armenia}
\email{h.avetisyan@yerphi.am}

\begin{abstract}
We incorporate Zernike-mode adaptive-optics correction into the extended Huygens--Fresnel description of spontaneous parametric down-conversion (SPDC) waves degraded by atmospheric turbulence. Using the closed-form correlation between the turbulence-induced phase at a point and the Zernike coefficients over the aperture, known from classical adaptive optics, we write the residual phase structure function of the two-photon wave for arbitrary modes. For tilt correction, we derive a closed-form two-photon detection probability valid in the Fresnel regime. It shows how much the correction reduces the turbulent broadening of the coincidence profile, and it reproduces the numerically exact ratio of corrected to uncorrected peak coincidence probabilities to within $3\%$.
\end{abstract}

\maketitle

\section{Introduction}
The transmission of entangled photon pairs through free space is a basic requirement for quantum networks, quantum key distribution and long-distance tests of quantum mechanics. SPDC is the standard source of such pairs, and their transverse spatial correlations provide entanglement in a high-dimensional space~\cite{walborn}. In the atmosphere, refractive-index fluctuations distort the phase front of the SPDC wave and broaden the two-photon correlations, lowering coincidence rates at the receiver~\cite{avetisyan16,avetisyan17}.

Adaptive optics (AO) has been used to mitigate turbulence in astronomy and classical free-space communication~\cite{Tyson1991,Davies}. Modal compensation has been described by decomposing the atmospheric phase into Zernike polynomials, which gives the residual phase variance after a given number of modes is removed~\cite{Noll}. The resolution of compensated systems~\cite{Fried66,Wang1977,Wang1978} and the irradiance of phase-compensated focused Gaussian and collimated beams~\cite{Wang1978AO} have been evaluated, and Mellin-transform techniques have given many Zernike-filtered turbulence quantities in closed form~\cite{Sasiela}. In classical links AO has been used to compensate orbital-angular-momentum beams~\cite{Ren2014OL,Ren2014Optica}, and in quantum links to protect the entanglement of twisted photons~\cite{Leonhard2018}. Spatial correlations of SPDC photons allow some aberrations to be canceled passively: even-order aberrations in quantum interferometry~\cite{Bonato} and odd-order ones in correlated-photon imaging~\cite{Simon2010,Filpi}. Inverting the transverse coordinate of one photon makes the turbulent term of the two-photon amplitude, $\psi(\br,\bs)+\psi(-\br,-\bs)$, even under inversion, so that odd-order aberrations, tilt included, cancel also in turbulence~\cite{Pereira2013}. Without inversion both photons acquire the same phase, tilt is doubled rather than canceled, and active correction is required. The even aberrations that inversion leaves can be treated with the same modal formalism. For SPDC waves, the two-photon detection probability depends on the turbulent phase through a fourth-order field moment, and an analytical description of modal correction in this setting is missing.

In previous works, we introduced two-photon Zernike states~\cite{Avetisyan25Z} and described their propagation in turbulence within the quadratic approximation of the structure function~\cite{Avetisyan2026}. There, Zernike modes describe the pump and detection modes, whereas here they describe the aberrations of the turbulence-induced phase. Within the quadratic approximation, the turbulent phase acts as a pure random tilt, which shifts the two-photon spot at the receiver, so tilt correction would remove the turbulent effect entirely, whereas for Kolmogorov turbulence tilt carries about $87\%$ of the phase variance over the aperture~\cite{Noll}. We therefore treat the tilt-corrected residual with the exact Kolmogorov statistics. The correlation between the phase at a point and the Zernike coefficients over the aperture, left as a numerical integral or a truncated series in early treatments~\cite{Wang1977,Wang1978}, was given in closed form by Hu et al.~\cite{Hu1989} through a Weber--Schafheitlin integral, and we use it, with the spherical-wave Fried parameter, for SPDC waves. Applying the quadratic approximation only to the uncorrected term that remains after the modal subtraction then yields a consistent analytical detection probability for tilt-corrected SPDC waves, which we test against a numerical evaluation with the exact $5/3$ law.

\section{Theory}
We use the Zernike modes $Z_n^m(\bv)=\sqrt{n+1}\,R_n^{|m|}(v)\,e^{im\theta}$ on the unit disk $\mathcal D$, with $\bv=(v,\theta)$ and $R_n^{|m|}$ the radial polynomials, normalized as $\int_{\mathcal D}\d^2v\,Z_n^mZ_{n'}^{m'*}=\pi\delta_{nn'}\delta_{mm'}$~\cite{Noll} (conventions in Appendix~\ref{app_conv}). The key property used below is the Zernike--Bessel identity~\cite{Noll}
\begin{align}
    \int_0^1 \d v\, v\, R_n^{|m|}(v)\,J_{|m|}(a v) = (-1)^{\frac{n-|m|}{2}}\frac{J_{n+1}(a)}{a},
    \label{eq_ZB}
\end{align}
where $J_\nu$ is the Bessel function of the first kind.

\subsection{Extended Huygens--Fresnel principle}
Within the paraxial approximation, the extended Huygens--Fresnel principle gives the field at the point $\br$ of the plane $z$ as~\cite{Andrews}
\begin{align}\label{ext_Huygens_Fresnel}
U(\br,z)=\frac{ke^{ikz}}{2\pi iz}\int \d^2s\ U_0(\bs,0)\,e^{\frac{ik\vert\br-\bs\vert^2}{2z}+\psi(\br,\bs)},
\end{align}
where $\psi(\br,\bs)=\chi(\br,\bs)+i\phi(\br,\bs)$ is the random part of the complex phase of a spherical wave propagating from $(\bs,0)$ to $(\br,z)$. Throughout, $k$ is the wavenumber of the degenerate down-converted photons. For the Kolmogorov spectrum $\Phi_n(\kappa)=0.033\,C_n^2\kappa^{-11/3}$, the structure function of $\phi(\br,\bs)$ with respect to the source coordinate, $D_0(Q)=\langle[\phi(\br,\bs_1)-\phi(\br,\bs_2)]^2\rangle$, is by reciprocity~\cite{Shapiro1971} the phase structure function of a spherical wave emitted from $\br$ and observed at $\bs_1$ and $\bs_2$,
\begin{align}
    D_0(Q) &= 8\pi^2k^2z\int_0^1\d\xi
    \int_0^\infty \d\kappa\,\kappa\,\Phi_n(\kappa)\big[1-J_0(\kappa\xi Q)\big],
    \label{eq_D0}
\end{align}
which evaluates to
\begin{align}
    D_0(Q) &= 1.09\,k^2C_n^2z\,Q^{5/3}=
    6.88\left(\frac{Q}{r_0}\right)^{5/3},
    \label{eq_D0val}
\end{align}
where $Q=|\bs_1-\bs_2|$, $\xi = 1 - z'/z$, and $z'$ is the distance of the turbulent layer from the source plane. $r_0=(0.159\,k^2C_n^2z)^{-3/5}$ is the Fried parameter. The coherence radius of a spherical wave is related via $\rho_0=(0.545\,k^2 C_n^2 z)^{-3/5} = r_0/2.1$. Noll's results for the Zernike coefficients of Kolmogorov phase were derived for a plane wave~\cite{Noll}. Since they depend only on the $5/3$ form of the structure function, they hold here with the spherical-wave $r_0$.

\section{Corrected two-photon detection probability}
\begin{figure}[t]
    \centering
    \includegraphics[width=\linewidth]{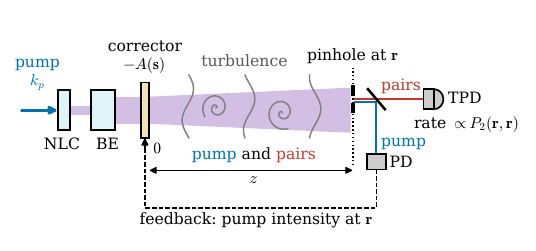}
    \caption{Scheme. A thin nonlinear crystal (NLC) pumped at wavenumber $k_p$ emits photon pairs, which travel together with the residual pump. A beam expander (BE) forms an enlarged image of the source on the plane $z=0$, where the wavefront corrector changes the optical path by $-A(\mathbf{s})/k$ for all the light, which is a phase $-A(\mathbf{s})$ for each photon and, since $k_p=2k$, $-2A(\mathbf{s})$ for the pump. After propagation over $z$, a pinhole at the transverse position $\mathbf{r}$ of the detection plane passes the light to a dichroic mirror, which sends the pairs to a two-photon detector (TPD), counting them at a rate proportional to $P_2(\mathbf{r},\mathbf{r})$, and the residual pump to a photodiode (PD), whose signal is fed back to the corrector over a classical channel. The shaded beam contains both the pump and the pairs, and $P_2(\mathbf{r},\mathbf{r})$ follows the mean intensity profile of the pump. Not to scale.}
    \label{fig_setup}
\end{figure}

For a thin nonlinear crystal, the two-photon amplitude at the output face of the crystal is proportional to $E_p(\bs)\,\delta(\bs_1-\bs_2)$~\cite{Monken1998,walborn}, where $E_p$ is the pump field, of wavenumber $k_p=2k$. The setup is sketched in Fig.~\ref{fig_setup}. A wavefront corrector (pre-compensator) with an aperture of radius $R$ and diameter $D=2R$ is placed in the plane $z=0$, where a beam expander forms an enlarged image of the crystal. Hereafter, $E_p$ and $\bs$ refer to this image plane. Both photons pass through the corrector and, being degenerate, receive the same phase shift, so the pair acquires the phase $2[\phi(\br,\bs)-A(\bs)]$. Since $k_p=2k$, this is also the phase acquired by the residual pump on the same path, with a deformable mirror imposing the same optical path at both wavelengths. In each realization the pump thus acquires the same phase as the pair, apart from the few-percent difference in the refractivity of air between the two wavelengths. If the log-amplitude fluctuations, which differ between the two wavelengths, are neglected, which holds for $\sigma_R^2\ll1$, the two-photon detection probability $P_2(\br,\br)$, Eq.~(\ref{p2}) below, is proportional to the mean intensity of the corrected pump at $\br$. Shaping the pump with a deformable mirror controls the two-photon wave function~\cite{Minozzi2013}, and pump steering has been studied for beam-wander correction~\cite{Pugh2016}. The pump transmitted to the detection plane is therefore a bright classical probe of the correction the pairs require: the coefficients can be found without a wavefront sensor by maximizing the pump intensity at $\br$~\cite{Lib2020}, for example mode by mode~\cite{Booth2007OL}, rather than the weak coincidence signal~\cite{Cameron2024,Bajar2025}. Maximizing the intensity converges to the tilt that maximizes the peak, rather than the Zernike tilt modeled here. The resulting peak ratio is therefore at least the $\eta$ computed below, which applies exactly to modal reconstruction from a wavefront sensor. Alternatively, a classical beacon at $\br$ sends light back to the transmitter. By reciprocity~\cite{Shapiro1971}, the phase it acquires equals $\phi(\br,\bs)$, so a wavefront sensor at the transmitter can measure it. In either case the corrector applies $-A(\bs)=-\sum_{j=2}^{N}a_jZ_j(\bs/R)$, which is the Zernike reconstruction of the phase over the corrected modes (Sec.~\ref{sec_modal}). We model the ideal reconstruction. Both photons, degenerate and emitted collinearly, are detected at the same point $\br$. Schematically, this is the rate of an ideal two-photon absorber at $\br$, proportional to $\langle E^{(-)2}(\br)E^{(+)2}(\br)\rangle$~\cite{M-W}. In practice, a beam splitter with two small detectors at conjugate points measures the same quantity. The probability of detecting both photons at $\br$ is
\begin{align} \label{p2}
    P_2(\br,\br) &= \left(\frac{k}{2\pi z}\right)^4\iint \d^2 s_1 \d^2s_2\,
    E_p(\bs_1) E^\ast_p(\bs_2)
    \nn&\times
    e^{\frac{ik}{z}\left[\vert\br-\bs_1\vert^2-\vert\br-\bs_2\vert^2 \right]}
    \nn&\times
    \left\langle e^{2\psi(\br,\bs_1)+2\psi^\ast(\br,\bs_2)}\,e^{-2i[A(\bs_1)-A(\bs_2)]}\right\rangle .
\end{align}
Treating $\psi$ as Gaussian, $\langle e^X\rangle=\exp(\langle X\rangle+\tfrac12{\rm Var}X)$, and with the moments of $\psi$ given in Ref.~\cite{Andrews} the average becomes $e^{\sigma^2_{sp}}e^{-2\DAO(\bs_1,\bs_2)}$. Here $e^{\sigma^2_{sp}}$ is an $\br$-independent scintillation factor, which cancels in all normalized quantities below, and
\begin{align}
    \DAO(\bs_1,\bs_2) = \Big\langle\big[\phi(\bs_1)-A(\bs_1)-\phi(\bs_2)+A(\bs_2)\big]^2\Big\rangle \label{eq_V}
\end{align}
is the residual phase structure function, with $\phi(\bs)\equiv\phi(\br,\bs)$ and $A$ reconstructed from $\phi(\br,\cdot)$, i.e.\ with the correction optimized for the detection point $\br$. Since the paths from $\bs_1$ and $\bs_2$ to $\br$ are separated by $\xi(\bs_1-\bs_2)$ at every distance $\xi$, whatever $\br$ is, $\DAO$ is independent of $\br$. Because the degenerate photons leave from the same point $\bs$ and are detected at the same point $\br$, they acquire identical turbulent phases. The phase in Eq.~(\ref{p2}) is therefore doubled, its variance is four times that of a single photon, and the single-photon factor $e^{-\DAO/2}$ becomes $e^{-2\DAO}$. Without correction, $\DAO=D_0(|\bs_1-\bs_2|)$.

In center-of-mass and difference coordinates, $\bS=(\bs_1+\bs_2)/2$ and $\bQ=\bs_1-\bs_2$, the Fresnel phase in Eq.~(\ref{p2}) is
\begin{align}
    \frac{k}{z}\left[\vert\br-\bs_1\vert^2-\vert\br-\bs_2\vert^2\right]=\frac{k_p}{z}\,(\bS-\br)\cdot\bQ .
    \label{eq_fresnel}
\end{align}
Dropping the term $(k_p/z)\bS\cdot\bQ$ is the Fraunhofer approximation, valid for $k_pw_p^2/z\ll1$. We keep it, so the results hold in the Fresnel regime.

\section{Modal compensation}\label{sec_modal}
We label modes either by $(n,m)$ or by Noll's single index $j$, with $j=1$ piston and $j=2,3$ the tilts~\cite{Noll}. The reconstruction is expanded over the first $N$ modes, piston excluded,
\begin{align}
    A(\bs)&=\sum_{j=2}^{N}a_j\,Z_j(\bs/R),\nn a_j&=\frac1\pi\int_{\mathcal D}\d^2v\,\phi(R\bv)\,Z_j^*(\bv).
\end{align}
With $\Delta\phi=\phi(\bs_1)-\phi(\bs_2)$, $\Delta A=A(\bs_1)-A(\bs_2)$ and $\Delta Z_j=Z_j(\bs_1/R)-Z_j(\bs_2/R)$,
\begin{align}
    \DAO = D_0(Q)-2\langle\Delta\phi\,\Delta A\rangle+\langle\Delta A^2\rangle .
    \label{eq_Vexp}
\end{align}
Since the phase is real, $A$ is real ($a_{n,-m}=a_{n,m}^*$ for the complex modes). The last term, $\langle\Delta A^2\rangle=\sum_{j,j'=2}^{N}\langle a_ja_{j'}^*\rangle\,\Delta Z_j\,\Delta Z_{j'}^*$, involves Noll's coefficient covariances~\cite{Noll} (Appendix~\ref{app_noll}). For tilt, $\langle|a_{2}|^2\rangle=\langle|a_3|^2\rangle=0.448\,(D/r_0)^{5/3}$.

Equation~(\ref{eq_Vexp}) is the decomposition used by Sasiela (Ch.~3 of Ref.~\cite{Sasiela}). Because a structure function compares the phase at two points rather than averaging it over the aperture, the cross term cannot be obtained from the aperture filter functions of the removed modes~\cite{Sasiela}. It has to be evaluated point by point, as done in closed form by Hu et al.~\cite{Hu1989}. Neglecting the cross term $-2\langle\Delta\phi\,\Delta A\rangle$ altogether, as in Fried's tilt-compensated MTF~\cite{Fried66}, overcorrects the MTF and fails for $D/r_0\gtrsim4$~\cite{Wang1977}. We do not assume the Zernike coefficients to be statistically independent, nor do we replace the Zernike modes by the statistically independent Karhunen--Lo\`eve functions~\cite{Sasiela,Wang1978}. The cross term contains the full structure function $D_0$, and therefore the correlations of the corrected modes with all uncorrected ones, while the last term of Eq.~(\ref{eq_Vexp}) uses Noll's full covariance among the corrected modes. For low-order correction, the Zernike modes are near optimal~\cite{Wang1978}.

The cross term is
\begin{align}
    \langle\Delta\phi\,\Delta A\rangle=\sum_{j=2}^{N}\big[h_j(\bs_1)-h_j(\bs_2)\big]\Delta Z_j,\label{eq_cross}
\end{align}
with $h_j(\bs)\equiv\langle\phi(\bs)\,a_j\rangle$. For homogeneous turbulence $\langle\phi(\mathbf x)\phi(\mathbf y)\rangle=B_0-\tfrac12D_0(|\mathbf x-\mathbf y|)$, where the phase variance $B_0$, infinite for Kolmogorov turbulence, drops out because $\int_{\mathcal D}Z_j=0$ for $j\neq1$ by orthogonality to piston, so that
\begin{align}
    h_{nm}(\bs)=-\frac1{2\pi}\int_{\mathcal D}\d^2v\,Z_n^{m*}(\bv)\,D_0(|\bs-R\bv|). \label{eq_h_def}
\end{align}

To evaluate Eq.~(\ref{eq_h_def}), we insert the spectral form~(\ref{eq_D0}) and expand $J_0(\kappa\xi|\bs-R\bv|)$ by Graf's addition theorem. The angular integral over the aperture then keeps a single Bessel order, the radial integral is Eq.~(\ref{eq_ZB}), and the remaining integral over spatial frequency, $\int_0^\infty\d t\,t^{-11/3}J_{|m|}(ts)J_{n+1}(tR)$, contains only two Bessel functions and is of Weber--Schafheitlin type (Ref.~\cite{Gradshteyn}, 6.574.1) (Appendix~\ref{app_deriv}). For $s\le R$ and $n+|m|>5/3$, i.e.\ for all modes beyond piston,
\begin{align}
    h_{nm}(\bs) &= 3\pi^2(0.033)\,k^2C_n^2z\,R^{5/3}
    \nn&\times\sqrt{n+1}\,(-1)^{\frac{n-|m|}{2}}\,e^{-im\theta_s}\,\mathcal K_n^{|m|}\!\left(\frac sR\right),
    \label{eq_h_closed}
\end{align}
with
\begin{align}
    \mathcal{K}_n^\mu(x) &= \frac{x^\mu\, \Gamma\left(\frac{\mu+n - 5/3}{2}\right)}{2^{11/3}\, \Gamma\left(\frac{n-\mu+17/3}{2}\right) \Gamma(\mu+1)}
    \nn&\times
    {}_2F_1\!\left( \tfrac{\mu+n-5/3}{2}, \tfrac{\mu-n-11/3}{2}; \mu+1; x^2 \right),\label{K-kernel}
\end{align}
where ${}_2F_1$ is the Gauss hypergeometric function. Its series converges for $s\le R$, including the aperture edge. We verified Eqs.~(\ref{eq_h_closed})--(\ref{K-kernel}) against direct numerical integration of Eq.~(\ref{eq_h_def}) for all modes with $n\le8$ (Appendix~\ref{app_checks}).

\subsection{Tilt correction}
For tilt ($n=1$, $|m|=1$) we use Noll's real modes $Z_2=2v\cos\theta=(Z_1^1+Z_1^{-1})/\sqrt2$ and $Z_3=2v\sin\theta$. Equation~(\ref{eq_h_closed}) gives the vector $\bh=(h_2,h_3)$,
\begin{align}
    \bh(\bs)=\frac{5}{11}\,6.88\left(\frac R{r_0}\right)^{5/3}{}_2F_1\!\left(\frac16,-\frac{11}6;2;\frac{s^2}{R^2}\right)\frac{\bs}{R},
    \label{eq_h_tilt}
\end{align}
where the prefactor follows from Eq.~(\ref{eq_h_closed}) with $r_0$ from Eq.~(\ref{eq_D0val}). Equation~(\ref{eq_h_tilt}) reproduces Wang's tilt functions [Eqs.~(B11) and (B12) of Ref.~\cite{Wang1977}]. With $\Delta Z_{2,3}=2Q_{x,y}/R$, where $Q_x$ and $Q_y$ are the Cartesian components of $\bQ$, the residual phase structure function, Eq.~(\ref{eq_Vexp}), becomes
\begin{align}
    \DAO(\bs_1,\bs_2)&=6.88\left(\frac Q{r_0}\right)^{5/3}-\frac4R\big[\bh(\bs_1)-\bh(\bs_2)\big]\cdot\bQ
    \nn&+4\times0.448\left(\frac D{r_0}\right)^{5/3}\frac{Q^2}{R^2}.
    \label{eq_V_tilt}
\end{align}
Its aperture average agrees with Noll's tilt-removed variance (Appendix~\ref{app_checks}).

\subsection{Analytical detection probability}
Near the aperture center, ${}_2F_1(\tfrac16,-\tfrac{11}6;2;s^2/R^2)=1-\tfrac{11}{72}s^2/R^2+\dots$. Setting ${}_2F_1=1$ makes $\bh$ linear in $\bs$, so that $[\bh(\bs_1)-\bh(\bs_2)]\cdot\bQ\propto Q^2$ and the last two terms of Eq.~(\ref{eq_V_tilt}) become
\begin{align}
    \DAO&\simeq D_0(Q)-6.88\,\gamma_t\left(\frac R{r_0}\right)^{5/3}\frac{Q^2}{R^2},
    \nn \gamma_t&=\frac{20}{11}-\frac{4\times0.448\times2^{5/3}}{6.88}=0.991,
    \label{eq_V_quad}
\end{align}
where $\gamma_t$ measures the quadratic phase removed by tilt correction, evaluated at the aperture center and therefore independent of the pair center $\bS$. The center value is used because the effective weight of the $\bS$ integral lies near the axis: the pump confines $\bS$ to within $w_p$, and the Fresnel phase $e^{i(k_p/z)\bS\cdot\bQ}$ concentrates it further. For a Gaussian pump $E_p(\bs)=e^{-s^2/w_p^2}$ with $w_p\lesssim R/2$, so that truncation by the aperture is small, we now apply the quadratic approximation $D_0(Q)\simeq2(Q/\rho_0)^2$~\cite{Andrews} to the uncorrected term only. The $\bS$ and $\bQ$ integrals in Eq.~(\ref{p2}) are then Gaussian, and
\begin{align}
    P_2(\br,\br)&=\left(\frac{k}{2\pi z}\right)^4\frac{\pi^2w_p^2}{2B}\,e^{\sigma^2_{sp}}\exp\!\left(-\frac{r^2}{W^2}\right),
    \label{eq_P2_closed}
\end{align}
where
\begin{align}
    W^2&=\frac{4Bz^2}{k_p^2}, \text{~~and}
    \nn B&=\frac1{2w_p^2}+\frac{k_p^2w_p^2}{8z^2}+\frac{4}{\rho_0^2}\left[1-\gamma_t\left(\frac{\rho_0}R\right)^{1/3}\right],
    \label{eq_B}
\end{align}
with $\gamma_t=0.991$ for tilt correction and $\gamma_t=0$ without correction. Equivalently,
\begin{align}
    W^2=\frac{W_p^2(z)}2+\frac{16z^2}{k_p^2\rho_0^2}\left[1-\gamma_t\left(\frac{\rho_0}R\right)^{1/3}\right],
    \label{eq_W_abcd}
\end{align}
where $W_p^2(z)=w_p^2(1+z^2/z_R^2)$, with $z_R=k_pw_p^2/2$, is the pump beam radius at $z$. In vacuum only the first term remains, and $P_2(\br,\br)\propto e^{-2r^2/W_p^2(z)}$ follows the intensity of the pump propagated to $z$~\cite{Monken1998}. Turbulence adds the second term, which the correction reduces by the factor in brackets. The peak relative to vacuum is $B_0/B$, where $B_0$ is the sum of the first two terms of Eq.~(\ref{eq_B}).

The bracket in Eq.~(\ref{eq_B}) has the structure of Fried's short-exposure structure function, $6.88(Q/r_0)^{5/3}[1-(Q/D)^{1/3}]$~\cite{Fried66}, with the coherence radius in place of the separation. The closed form requires $\gamma_t(\rho_0/R)^{1/3}<1$, i.e.\ $\rho_0\lesssim R$. A quadratic structure function is that of a pure random tilt. When $\rho_0\gtrsim R$, the tilt removed by the correction exceeds this entire quadratic term, and $B$ would fall below its vacuum value.

\section{Results}
\begin{figure}[t]
    \centering
    \includegraphics[width=\linewidth]{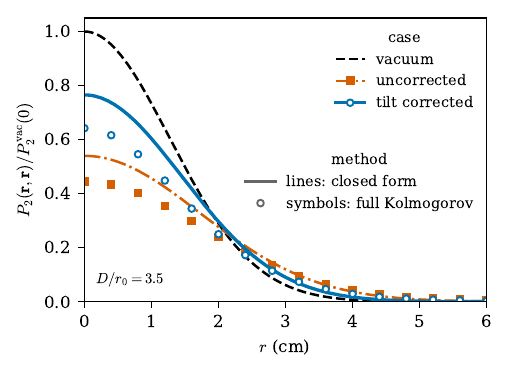}
    \caption{Tilt-corrected two-photon detection probability for lensless propagation over $z=1\,$km, with pump wavelength $351\,$nm, $w_p=2.5\,$cm and $D=10\,$cm. Lines: closed form, Eqs.~(\ref{eq_P2_closed})--(\ref{eq_B}); symbols: full Kolmogorov result. Profiles normalized to the vacuum peak for $D/r_0\approx3.5$, with the correction optimized for each $\br$: vacuum (black, dashed), uncorrected (orange, dash-dotted, squares), tilt corrected (blue, solid, open circles).}
    \label{fig_bench}
\end{figure}

We take a link of length $z=1\,$km, a pump at $351\,$nm with $w_p=2.5\,$cm in the enlarged image and $D=10\,$cm. Figure~\ref{fig_bench} compares Eq.~(\ref{eq_P2_closed}) with the full Kolmogorov result, obtained by integrating Eq.~(\ref{p2}) numerically with the exact residual~(\ref{eq_V_tilt}), the full hypergeometric kernel, Eqs.~(\ref{eq_h_closed})--(\ref{K-kernel}), and the finite aperture. For $C_n^2=3\times10^{-14}\,{\rm m}^{-2/3}$ ($r_0=2.8\,$cm, $D/r_0\approx3.5$), tilt correction raises the peak from $0.45$ to $0.64$ of its vacuum value and narrows the $1/e$ width of this profile from $26.0$ to $21.0\,$mm (vacuum: $18.0\,$mm, i.e.\ $W_p(z)/\sqrt2$, the pump spot at the crystal diffracted to $z$). The closed form gives $0.54\to0.77$ and $24.5\to20.5\,$mm. Tilt correction thus removes about two thirds of the turbulent broadening $W^2-W_{\rm vac}^2$, less than its $87\%$ share of the phase variance: the detection probability is set by phase differences over $\rho_0<R$, where tilt accounts for the fraction $\gamma_t(\rho_0/R)^{1/3}\approx0.64$ of $D_0$.

Because the quadratic approximation underestimates $D_0$ at separations below $\rho_0$, where $(Q/\rho_0)^2<(Q/\rho_0)^{5/3}$, the closed form places the absolute peak above the full Kolmogorov value. Over $1\le D/r_0\le5$, where $\sigma_R^2\lesssim1$, the relative difference of the peak values grows from $9\%$ to $23\%$ without correction and from $7\%$ to $20\%$ with it. The same approximation enters both cases, and the bias largely cancels in the peak ratio
\begin{align}
    \eta=\frac{P_2^{\rm tilt}(0,0)}{P_2^{\rm unc}(0,0)}=\frac{B_{\rm unc}}{B_{\rm tilt}},
    \label{eq_eta}
\end{align}
where the second form follows from Eq.~(\ref{eq_P2_closed}), with $B_{\rm unc}$ and $B_{\rm tilt}$ given by Eq.~(\ref{eq_B}) with $\gamma_t=0$ and $\gamma_t=0.991$. Computing $\eta$ both ways at each $D/r_0$ in this range, the closed form differs from the full Kolmogorov value by at most $3\%$ ($2\%$ at $D/r_0=3.5$). The full Kolmogorov $\eta$ rises from $1.09$ at $D/r_0=1$ to $1.59$ at $D/r_0=5$. It grows with $D/r_0$ because, in the near field, turbulence affects the profile appreciably only once $\rho_0$ is small compared with the pump waist.

Equations~(\ref{eq_h_closed})--(\ref{K-kernel}) are the closed form of Hu et al.~[Eq.~(C1) of Ref.~\cite{Hu1989}], derived there for a plane wave, which removed the angular quadrature left by Wang~\cite{Wang1977} and the truncated expansion used by Wang and Markey~\cite{Wang1978}. We verified them against Wang's tilt functions and direct quadrature (Appendix~\ref{app_checks}).

These results are those of ideal correction, with $A$ known exactly, whether from pump feedback or a beacon. They set the target for a practical system, in which sensor noise and finite correction bandwidth recover a fraction of them. The model further assumes a thin crystal, a Kolmogorov spectrum without outer scale, which would mainly reduce the tilt, and weak turbulence, with the spherical-wave Rytov variance $\sigma_R^2=0.5\,C_n^2k^{7/6}z^{11/6}\lesssim1$ ($0.6$ at $D/r_0\approx3.5$). The $5/3$ law of Eq.~(\ref{eq_D0val}) is that of the wave structure function, which enters the uncorrected term as in the extended Huygens--Fresnel principle. In the cross term and Noll's covariances, which involve separations of the order of the aperture, it equals the phase structure function for $\sqrt{z/k}\ll R$, satisfied here ($\sqrt{z/k}\approx1.1\,$cm, $R=5\,$cm).

\section{Conclusion}
We have incorporated Zernike-mode adaptive-optics correction into the extended Huygens--Fresnel description of SPDC waves in atmospheric turbulence. For tilt correction, applying the quadratic approximation after the modal subtraction, rather than before it, gives a closed-form two-photon detection probability valid in the Fresnel regime. Tilt correction multiplies the turbulent broadening, Eq.~(\ref{eq_W_abcd}), by $1-\gamma_t(\rho_0/R)^{1/3}$, and the closed form reproduces the full Kolmogorov peak ratio $\eta$ to within $3\%$. For arbitrary modes, the residual phase structure function follows from the closed-form correlation between the turbulent phase and its Zernike reconstruction~\cite{Hu1989} and Noll's covariances, Eq.~(\ref{eq_Vexp}). The Gaussian closed form, however, relies on the quadratic form specific to tilt. A single phase screen in the image plane of the crystal reproduces the model exactly and offers a direct laboratory test.

\appendix

\section{Zernike conventions}\label{app_conv}
For integers $n\ge0$ and $m$ with $n-|m|\ge0$ and even, the Zernike modes on the unit disk $\mathcal D$ are~\cite{Noll}
\begin{align}
    Z_n^m(\bv) &=
    \begin{cases}
        \sqrt{n+1}\,R_n^{|m|}(v)e^{im\theta}, &\quad 0\leq v \leq 1, \\
        \qquad 0 & \quad v>1,
    \end{cases}
    \\
    R_n^{|m|}(v) &= \sum_{k=0}^{\frac{n-|m|}{2}}\frac{(-1)^k(n-k)!\;v^{n-2k}}{k!\left(\frac{n+|m|}{2}-k\right)!\left(\frac{n-|m|}{2}-k\right)!},
\end{align}
with $\bv=(v,\theta)$ in polar coordinates. They satisfy
\begin{align}
    \int \d^2 v\, Z_n^{m}(\bv)\,Z_{n'}^{m'*}(\bv)  &= \pi\,\delta_{n n'}\,\delta_{m m'},\label{orth}\\
    \sum_{n,m} Z_n^{m}(\bv_1)\,Z_n^{m*}(\bv_2)  &=\pi \,\delta_{\mathcal D}(\bv_1-\bv_2),\label{compl}
\end{align}
where $\delta_{\mathcal D}(\bv_1-\bv_2)=\chi_{\mathcal D}(\bv_1)\chi_{\mathcal D}(\bv_2)\,\delta(\bv_1-\bv_2)$ is the kernel of the projection onto functions supported on $\mathcal D$ and $\chi_{\mathcal D}$ is its indicator function. With $\widetilde{f}(\bq)=\int\d^2v\,f(\bv)\,e^{2\pi i\,\bv\cdot\bq}$ and $\bq=(q,\phi)$,
\begin{align}
    \widetilde{Z}_n^m(\bq)=2\pi i^n\sqrt{n+1}\,\frac{J_{n+1}(2\pi q)}{2\pi q}\, e^{im\phi},
    \label{Z-fourier}
\end{align}
which follows from the Zernike--Bessel identity, Eq.~(\ref{eq_ZB}). Noll's single index $j$ labels the real modes; $j=1$ is piston and $j=2,3$ are the tilts $Z_2=2v\cos\theta=(Z_1^1+Z_1^{-1})/\sqrt2$ and $Z_3=2v\sin\theta$. Orthogonality to piston gives $\int_{\mathcal D}Z_j=0$ for $j\neq1$, which removes the infinite phase variance from $h_j$ in Eq.~(\ref{eq_h_def}).

\section{Derivation of the kernel}\label{app_deriv}
The closed form is that of Hu et al.\ [Eq.~(C1) of Ref.~\cite{Hu1989}], derived there for a plane wave; we give the steps with the constants and the spherical-wave Fried parameter used here.

Insert the spectral form of the structure function, Eq.~(\ref{eq_D0}), with $\Phi_n(\kappa)=0.033\,C_n^2\kappa^{-11/3}$, into Eq.~(\ref{eq_h_def}). The constant term $1$ of $[1-J_0]$ integrates to zero against $Z_n^{m*}$ for $n\ge1$, so
\begin{align}
    h_{nm}(\bs)&=4\pi(0.033)k^2C_n^2z\int_0^1\d\xi\int_0^\infty\d\kappa\,\kappa^{-8/3}
    \nn&\times\int_{\mathcal D}\d^2v\,Z_n^{m*}(\bv)\,J_0(\kappa\xi|\bs-R\bv|).
    \label{h_start}
\end{align}

\emph{Angular integral.} With $\bs=(s,\theta_s)$, Graf's addition theorem gives
\begin{align}
J_0(\kappa\xi|\bs-R\bv|)&=\sum_{\ell=-\infty}^{\infty} J_\ell(\kappa\xi s)J_\ell(\kappa\xi Rv)
\nn&\times e^{i\ell(\theta_s-\theta_v)}.
\end{align}
Since $Z_n^{m*}\propto e^{-im\theta_v}$, the integral $\int_0^{2\pi}e^{-i(m+\ell)\theta_v}\d\theta_v=2\pi\delta_{\ell,-m}$ keeps only $\ell=-m$, and $J_{-m}J_{-m}=J_mJ_m$.

\emph{Radial integral.} The remaining integral over $v$ is the Zernike--Bessel identity, Eq.~(\ref{eq_ZB}), with $a=\kappa\xi R$:
\begin{align}
    &\int_{\mathcal D}\d^2v\,Z_n^{m*}(\bv)J_0(\kappa\xi|\bs-R\bv|)
    \nn&\quad=2\pi\sqrt{n+1}\,(-1)^{\frac{n-|m|}{2}}e^{-im\theta_s}
    \nn&\quad\times J_{|m|}(\kappa\xi s)\,\frac{J_{n+1}(\kappa\xi R)}{\kappa\xi R}.
    \label{ang_rad}
\end{align}

\emph{Spatial-frequency integral.} Substituting $t=\kappa\xi$ factorizes the $\xi$ integral, $\int_0^1\xi^{5/3}\d\xi=3/8$, and Eq.~(\ref{h_start}) becomes
\begin{align}
    h_{nm}(\bs)&=3\pi^2(0.033)k^2C_n^2z\,\sqrt{n+1}\,(-1)^{\frac{n-|m|}{2}}e^{-im\theta_s}
    \nn&\times\frac1R\int_0^\infty\d t\,t^{-11/3}J_{|m|}(ts)J_{n+1}(tR).
    \label{h_t}
\end{align}
This is a Weber--Schafheitlin integral (Ref.~\cite{Gradshteyn}, 6.574.1),
\begin{align}
    &\int_0^\infty J_\nu(\alpha t)J_\mu(\beta t)\,t^{-\lambda}\d t
    \nn&\quad=\frac{\alpha^\nu\,\Gamma\!\left(\frac{\nu+\mu-\lambda+1}2\right)}{2^\lambda\beta^{\nu-\lambda+1}\,\Gamma\!\left(\frac{-\nu+\mu+\lambda+1}2\right)\Gamma(\nu+1)}
    \nn&\quad\times{}_2F_1\!\left(\tfrac{\nu+\mu-\lambda+1}2,\tfrac{\nu-\mu-\lambda+1}2;\nu+1;\tfrac{\alpha^2}{\beta^2}\right),
    \label{WS}
\end{align}
valid for $0<\alpha<\beta$, ${\rm Re}(\nu+\mu-\lambda+1)>0$ and ${\rm Re}\,\lambda>-1$. With $\nu=|m|$, $\alpha=s$, $\mu=n+1$, $\beta=R$ and $\lambda=11/3$, the first condition is $s<R$ and the second is $n+|m|>5/3$, which holds for every mode beyond piston. The integral equals $R^{8/3}\mathcal K_n^{|m|}(s/R)$, which gives Eqs.~(\ref{eq_h_closed}) and (\ref{K-kernel}). At $s=R$ the hypergeometric series converges because $c-a-b=11/3>0$, so the result extends to the aperture edge by continuity.

\section{Noll's coefficient covariances}\label{app_noll}
For Kolmogorov turbulence~\cite{Noll},
\begin{align}
    \langle a_ja_{j'}^*\rangle &= 0.0072\,\pi^{8/3}\left(\frac{D}{r_0}\right)^{5/3}\delta_{mm'}
    \nn&\times(-1)^{\frac{n+n'-2|m|}{2}}\sqrt{(n+1)(n'+1)}
    \nn&\times
    \frac{\Gamma\!\left(\tfrac{14}{3}\right)\Gamma\!\left(\tfrac{n+n'-5/3}{2}\right)}
    {\Gamma\!\left(\tfrac{n-n'+17/3}{2}\right)\Gamma\!\left(\tfrac{n'-n+17/3}{2}\right)\Gamma\!\left(\tfrac{n+n'+23/3}{2}\right)},
\end{align}
valid for all $n,n'\ge1$, including $n=n'$. For tilt, $\langle|a_{2}|^2\rangle=\langle|a_3|^2\rangle=0.448\,(D/r_0)^{5/3}$. The coefficient $0.827$ in $\gamma_t$, Eq.~(\ref{eq_V_quad}), is $4\times0.448\times2^{5/3}/6.88$.

\section{Numerical checks}\label{app_checks}
\emph{Kernel.} Equations~(\ref{eq_h_closed}) and (\ref{K-kernel}) were compared with direct two-dimensional quadrature of Eq.~(\ref{eq_h_def}) for all modes with $n\le8$ and $0\le s\le R$. The absolute differences are of order $10^{-5}$ of the prefactor and decrease as the quadrature grid is refined, roughly as the inverse square of the number of nodes, so they are set by the quadrature.

\emph{Wang's tilt functions.} Wang obtained the tilt correlations as one-dimensional integrals [Eqs.~(B11) and (B12) of Ref.~\cite{Wang1977}]. Evaluating these numerically reproduces Eq.~(\ref{eq_h_tilt}) to machine precision.

\emph{Tilt-removed variance.} Averaging $\tfrac12\DAO$ of Eq.~(\ref{eq_V_tilt}) uniformly over pairs of points in the aperture (Monte Carlo, $4\times10^6$ pairs) gives $0.133\,(D/r_0)^{5/3}$, in agreement with Noll's tilt-removed variance $0.134\,(D/r_0)^{5/3}$~\cite{Noll}.

\begin{acknowledgments}
The author thanks Armen G. Hayrapetyan and Vahagn Abgaryan for discussions. This work was supported by HESC (Higher Education and Science Committee) of Armenia, Grants No.~24FP-1F030 and 23/2IRF-1C003.
\end{acknowledgments}

\bibliography{references}

\end{document}